\pdfoutput=1
\PassOptionsToPackage{hyphens}{url}
\documentclass[sigconf, screen, nonacm]{acmart}

\setcopyright{none}
\usepackage{array}
\usepackage{xspace}
\usepackage{algorithm}
\usepackage[noend]{algpseudocode}
\usepackage{subcaption}

\makeatletter
\renewcommand\fs@ruled{\def\@fs@cfont{\bfseries}\let\@fs@capt\floatc@ruled
  \def\@fs@pre{\normalcolor\hrule height.8pt depth0pt \kern2pt}\def\@fs@post{\kern2pt\hrule\relax}
  \def\@fs@mid{\kern2pt\hrule\kern2pt}\let\@fs@iftopcapt\iftrue}
\makeatother

\def\noeditingmarks{}
\usepackage{peanutgallery}

\newcommand{\sys}{D\'{e}dale-Sim\xspace}

\newcommand{\budget}[1]{}

\AtBeginEnvironment{table}{\small}
\AtBeginEnvironment{table*}{\small}
\usepackage{enumitem}
\newenvironment{denseitemize}{
	\begin{itemize}[topsep=2pt, partopsep=0pt, leftmargin=1.0em]
		\setlength{\itemsep}{2pt}
		\setlength{\parskip}{0pt}
		\setlength{\parsep}{0pt}
	}{\end{itemize}}


\begin{document}

\title{D\'{e}dale: Exploring Spatiotemporal DVFS for Concurrent Workloads on Power-Limited GPUs}
\author{Xinting Jiang}
\affiliation{%
  \institution{Brown University}
  \city{Providence}
  \state{RI}
  \country{USA}}
\author{Jae-Won Chung}
\affiliation{%
  \institution{University of Michigan}
  \city{Ann Arbor}
  \state{MI}
  \country{USA}}
\author{Anhang Li}
\affiliation{%
  \institution{University of Michigan}
  \city{Ann Arbor}
  \state{MI}
  \country{USA}}
\author{Ruofan Wu}
\affiliation{%
  \institution{University of Michigan}
  \city{Ann Arbor}
  \state{MI}
  \country{USA}}
\author{Junyi Luo}
\affiliation{%
  \institution{Brown University}
  \city{Providence}
  \state{RI}
  \country{USA}}
\author{Mosharaf Chowdhury}
\affiliation{%
  \institution{University of Michigan}
  \city{Ann Arbor}
  \state{MI}
  \country{USA}}
\author{Dennis Sylvester}
\affiliation{%
  \institution{University of Michigan}
  \city{Ann Arbor}
  \state{MI}
  \country{USA}}
\author{Mehdi Saligane}
\affiliation{%
  \institution{Brown University}
  \city{Providence}
  \state{RI}
  \country{USA}}
\renewcommand{\shortauthors}{Jiang et al.}

\begin{abstract}
Power limits often constrain GPU performance.
Temporal dynamic voltage and frequency scaling (DVFS) adjusts a single shared voltage and clock across all cores over time, so power throttling affects all concurrent kernels.
Spatiotemporal DVFS gives groups of cores independent voltages and frequencies, allowing a GPU to devote more power to work that determines completion time.
We present \sys, an event-driven simulator for exploring when temporal and spatiotemporal DVFS can save energy or improve performance on a single GPU.
Using microbenchmarks and one kernel profile per workload, \sys predicts the power and latency of concurrent kernels.
\sys simulates how each domain's voltage and frequency change over time as the power controller responds to board power, including voltage regulator losses and temperature-dependent leakage.
As new operating points take effect, \sys updates kernel progress and power draw, accounting for clock transition delays and contention in the shared memory system.
The model uses relative voltage--frequency curves that we infer from microbenchmark power measurements on NVIDIA Ampere, Hopper, and Blackwell GPUs.
We validate \sys against measurement on all three generations.
Its mean absolute errors in time and energy are 7.6--11.1\% for single kernels, 1.6--3.5\% for concurrent kernels, and 2.7--3.0\% for multi-GPU training steps.
We then use \sys to evaluate spatiotemporal DVFS in three scenarios: distributed training, large language model serving with chunked prefill, and multi-tenant serving.
Without slowing critical work, \sys predicts that independent domains save 11.6\%, 9.8\%, and 17.6\% of the energy on average in these scenarios on an A100, and 8.2\% on an end-to-end training step.
Exploring domain granularity, we find that one domain per graphics processing cluster (GPC), the GPU's existing core cluster, is the sweet spot: seven such domains occupy less than 0.7\% of an A100 die, whereas finer domains add area and power for almost no further saving.
\end{abstract}

\maketitle

\section{Introduction}
\label{sec:intro}

Power is a key bottleneck in modern AI infrastructure, and individual accelerators like GPUs are no exception.
With growing GPU compute density, the Thermal Design Power (TDP) of a single GPU has grown rapidly across generations: from 400~W on the NVIDIA A100~\cite{a100wp} to over 1 kW on Blackwell GPUs~\cite{blackwellarch}, and up to 2.3 kW on upcoming Rubin GPUs~\cite{rubintdp}.
However, such an increased TDP is still not enough; sustained workloads often fail to reach their theoretical peak throughput because the chip hits its TDP limit before the cores reach their maximum clock frequency~\cite{he2024predictable}.
This means that managing power as a computing resource is critical to getting the most out of the silicon.

In order to stay within the TDP, GPUs have an on-board power controller that dynamically lowers the shared supply voltage and clock frequency of the cores when the power draw exceeds the TDP (\S\ref{sec:bg-arch}).
In traditional GPU workloads, kernels executed one by one across all cores, so placing all cores in a single voltage and frequency (V/f) domain naturally matched the workload.
However, we observe that modern AI workloads, in order to hide latency and improve hardware utilization, increasingly run either multiple heterogeneous kernels \emph{concurrently} on different subsets of GPU cores, or a single kernel with internally heterogeneous work distributes computation across cores (\S\ref{sec:bg-corun}).
For example, distributed training and serving overlaps matrix multiplication with cross-GPU communication~\cite{nanoflow,t3,kareus,inflight}, LLM serving runs prefill together with decode~\cite{sarathiserve,podattention}, and multi-tenant serving shares one GPU across models with different latency targets~\cite{orion,lithos,powerweave,enertune-sosp26}.
A single V/f domain across all cores therefore creates a fundamental misalignment between workload structure and hardware control: software now runs heterogeneous workloads side by side on separate cores, but hardware still locks all cores to a single voltage and frequency.

\begin{figure}[t]
  \centering
  \captionsetup[sub]{skip=1pt}
  \begin{subfigure}{\columnwidth}
    \includegraphics[width=\columnwidth]{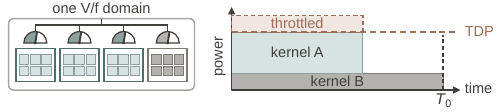}
    \caption{One V/f domain}
    \label{fig:teaser-a}
  \end{subfigure}
  \vspace{2pt}
  \begin{subfigure}{\columnwidth}
    \includegraphics[width=\columnwidth]{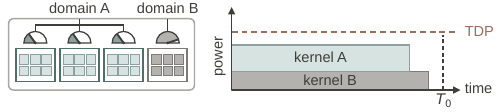}
    \caption{Two V/f domains}
    \label{fig:teaser-b}
  \end{subfigure}
  \captionsetup{skip=4pt}
  \caption{Concurrent kernels A and B on a TDP-limited GPU, where B holds the critical path.
  A single V/f domain throttles both kernels as A finishes early, whereas two domains scale down only A so B runs unthrottled and finishes before $T_0$.}
  \label{fig:teaser}
\end{figure}

More than a decade ago, multi-core CPUs faced a similar challenge and evolved from a single V/f domain across all cores to per-core or per-cluster V/f domains as workloads became heterogeneous~\cite{kim2008percore,burton2014fivr,toprak2014power8}.
We believe a similar exploration for GPUs is due (\S\ref{sec:mot-cases}).
Specifically, during concurrent execution, one kernel typically determines the critical path while the other has timing slack (Figure~\ref{fig:teaser}).
Under a single V/f domain, the non-critical kernel runs at the same high voltage and frequency as the critical kernel and wastes energy, while chip-wide power throttling slows both kernels alike (Figure~\ref{fig:teaser-a}).
Adjusting one shared V/f across all cores over time (\emph{temporal DVFS})~\cite{zeus,perseus,kareus,dynamollm} cannot resolve this dilemma, because the slack lies \emph{beside} the critical path in space rather than before or after it in time.
Exploiting that slack requires \emph{spatiotemporal DVFS}, which partitions the cores into multiple V/f domains with independent clocks and on-die voltage regulators.
Domains with slack can scale down in V/f to save energy or free power headroom for the critical domain (Figure~\ref{fig:teaser-b}).

GPU performance simulation and power modeling have been widely studied, but existing tools cannot evaluate spatiotemporal DVFS across real AI workloads.
Cycle-level simulators and power models such as GPGPU-Sim~\cite{gpgpusim}, GPUWattch~\cite{gpuwattch}, Accel-Sim~\cite{accelsim}, and AccelWattch~\cite{accelwattch} are far too slow to run full training steps, and although some support DVFS operating points, they do not model closed-loop power and thermal control over time.
High-level AI estimators~\cite{llmcompass,vidur,vtrain} are fast, but they assume static hardware operating points without voltage scaling or regulator losses, and emulating domains across separate GPUs~\cite{powerweave} approximates shared cache and memory contention with a measured margin and gives each domain its own power limit.
We therefore require a tool to determine how fine-grained GPU V/f domains should be, how to control them at runtime, and when their energy or performance gains outweigh their hardware overheads.

To answer these questions, we design a spatiotemporal DVFS mechanism for GPUs and build \sys, an event-driven simulator that models multi-domain GPUs from workload execution down to the physical hardware layer.
Our mechanism groups GPU cores into logical V/f domains for concurrent kernels and runs an online controller in GPU firmware that adjusts per-domain clocks in microseconds under the board power limit, without changing kernel code.
\sys simulates full execution timelines by combining a calibrated kernel time and power model with discrete-event simulation of concurrent kernels, shared cache and memory contention, and closed-loop power control.
At the hardware layer, \sys directly accounts for on-die voltage regulator losses, cross-domain execution, and board-level thermal dynamics and temperature-dependent leakage as voltages and clocks change over time.

We validate \sys against hardware measurements on NVIDIA A100, H100, and B200 GPUs, where it predicts the time and energy of full training steps, each a forward and backward pass over one batch with its gradient all-reduce, within 2.7--3.0\% on the A100 and H100, and simulates a Llama~3.2 3B step that takes about 0.3~s on an A100 in about 1.7~s on one CPU core.
Using \sys, we find that placing domain boundaries at the GPU's existing core clusters reuses existing clock crossings to add zero memory latency and at most 0.65\% die area on an A100, whereas finer per-core domains pay steep area and power costs for almost no extra gain.
When a critical kernel runs alongside a kernel with slack, spatiotemporal DVFS saves 11.6\% of energy on average in controlled training on the A100 (10.7\% on the H100), 8.2\% in end-to-end training, 9.8\% in controlled serving, and 17.6\% in multi-tenant serving, whereas temporal DVFS saves at most 3.4\% on average.
Under the power limit, optimizing for speed instead cuts latency by up to 4.2\% on average.

In summary, we make the following contributions:
\begin{denseitemize}
  \item We design a spatiotemporal DVFS mechanism that groups GPU cores into V/f domains and coordinates per-domain clocks in firmware under a shared power limit.
  \item We develop \sys, a fast, validated event-driven simulator that models concurrent kernels, closed-loop power control, on-die regulator losses, and thermal dynamics over time.
  \item Using \sys calibrated to A100, H100, and B200 GPUs, we show that cluster-level domains are the hardware sweet spot, and spatiotemporal DVFS improves both energy and latency for concurrent heterogeneous workloads. %
\end{denseitemize}

\section{Background and Motivation}
\label{sec:background}
\label{sec:motivation}

We begin by introducing the GPU execution hierarchy, board power control, and voltage--frequency scaling (\S\ref{sec:bg-arch}).
Then, we describe how modern AI systems co-schedule concurrent kernels on one GPU (\S\ref{sec:bg-corun}), and explain why chip-wide power throttling causes inefficiency during concurrent execution (\S\ref{sec:mot-cases}).

\subsection{GPU Architecture}
\label{sec:bg-arch}
\label{sec:bg-tdp}
\label{sec:bg-dvfs}
In this paper, we focus on NVIDIA datacenter GPUs and use their architectural terminology throughout.
An application submits work to a GPU as a sequence of \emph{kernels}, each launched as a grid of independent thread blocks~\cite{cudaguide}.
A hardware work distributor dispatches these thread blocks across streaming multiprocessors (SMs) as resources free up, and each SM runs one or more thread blocks.
Pairs of SMs form texture processing clusters (TPCs), and several TPCs form a graphics processing cluster (GPC), while production chips disable a subset of fabricated units on the die to improve manufacturing yield.
All active GPCs access the shared L2 cache and high-bandwidth memory (HBM), and the board enforces a thermal design power (TDP) limit to keep package power delivery within design bounds (Table~\ref{tab:arch})~\cite{a100wp,h100wp,blackwellarch}.
When an application launches kernels on separate CUDA streams, the work distributor can assign their thread blocks to disjoint SMs, so one GPU executes several kernels concurrently.

\begin{table}[t]
  \centering
  \caption{Core hierarchy and board power limits of the three GPUs.}
  \label{tab:arch}
  \begin{tabular*}{\columnwidth}{@{\extracolsep{\fill}}lrrrr@{}}
    \toprule
    \textit{Enabled / on die} & GPCs & TPCs & SMs & Power limit (W) \\
    \midrule
    A100~\cite{a100wp} & 7\,/\,8 & 54\,/\,64 & 108\,/\,128 & 400 \\
    H100~\cite{h100wp} & 8\,/\,8 & 66\,/\,72 & 132\,/\,144 & 700 \\
    B200~\cite{blackwellultra} & 8\,/\,8 & 74\,/\,80 & 148\,/\,160 & 1{,}000 \\
    \bottomrule
  \end{tabular*}
\end{table}

Current datacenter GPUs place all SMs in a single voltage and frequency (V/f) domain.
Once the host driver configures the board power limit (i.e., TDP), an on-board power controller in GPU firmware reactively monitors board power and adjusts this shared voltage and frequency, up to the GPU's maximum frequency, to stay within the limit.

\subsection{Concurrent Kernels}
\label{sec:bg-corun}
\begin{figure}[t]
  \centering
  \includegraphics[width=\columnwidth]{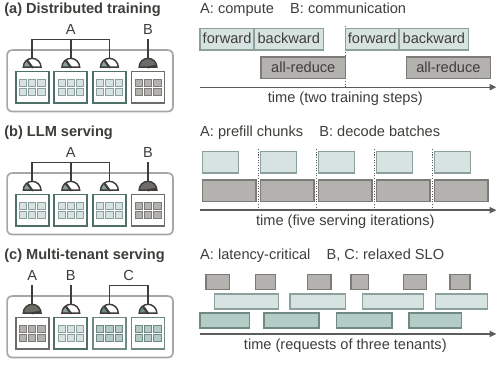}
  \caption{Three concurrent AI workload patterns on a single GPU.
  Each row shows the spatial partition into V/f domains on the left and the execution timeline on the right, where the critical work runs at a higher V/f than the work with slack.}
  \label{fig:scenarios}
\end{figure}

Traditional GPU workloads execute one kernel at a time across all SMs, so placing all SMs in a single V/f domain matches a uniform workload.
To hide latency and improve hardware utilization, modern AI systems increasingly depart from this model and execute \emph{multiple kernels concurrently} on one GPU, with different resource bottlenecks or latency targets simultaneously on disjoint subsets of SMs~\cite{nanoflow,kareus,lithos}.

We identify three such workload patterns that are common in today's AI systems (Figure~\ref{fig:scenarios}).
First, distributed training overlaps cross-GPU communication kernels on a subset of SMs with compute kernels on the remaining SMs (Figure~\ref{fig:scenarios}a)~\cite{pytorchddp,pytorchfsdp,coconet,centauri,lancet,domino,concerto,kareus,inflight,litsilicon}. 
Second, LLM serving engines batch requests at the iteration level~\cite{orca,vllm,sglang} and co-schedule prefill chunks and decode batches in each serving iteration (Figure~\ref{fig:scenarios}b)~\cite{sarathiserve,vllmgithub,sglanggithub}, and recent systems run the two phases or overlap communication concurrently within one GPU~\cite{podattention,nanoflow,tokenweave}.
Third, in multi-tenant serving, spatial partitioning mechanisms~\cite{nvidiamps,nvidiamig,greenctx} divide one GPU's SMs across independent tenants with different service-level objectives (SLOs), so kernels from multiple tenants execute side by side on separate SM partitions (Figure~\ref{fig:scenarios}c)~\cite{paella,orion,reef_tocs,lithos,powerweave}.

Such a shift from uniform single-kernel execution to concurrent kernel execution, and the resulting \emph{misalignment} between workload structure and hardware control scope, makes it natural to explore GPU power management beyond a single V/f domain across all SMs.

\subsection{Power Throttling}
\label{sec:mot-cases}

Sustained AI workloads often reach the board power limit~\cite{azure-llm-power}, which forces the power controller to lower the shared voltage and frequency below the GPU's maximum frequency~\cite{powersloshing}.
When concurrent kernels run on disjoint SMs, one kernel typically holds the critical path or a strict latency target, while the other has timing slack.
Because all SMs share one V/f domain, the non-critical kernel runs at the same high voltage and frequency as the critical kernel, finishes early, and leaves its SMs idle while the critical kernel continues (Figure~\ref{fig:teaser-a}).
At the same time, high power draw from the non-critical kernel pushes board power against the limit and triggers a chip-wide frequency reduction that slows the critical kernel.
Adjusting one shared V/f across all SMs over time (\emph{temporal DVFS})~\cite{zeus,perseus,kareus,dynamollm} cannot resolve this dilemma.
Lowering the shared frequency while both kernels overlap still slows the critical kernel, whereas waiting until the non-critical kernel finishes fails to save power or energy during the overlap.
Exploiting this slack without delaying critical work therefore requires scaling voltage and frequency independently across disjoint SMs at the same time.

In distributed training, for example, when communication takes 25\% longer than concurrent compute, the compute SMs could run 20\% slower and still finish on time.
On an A100, this frequency reduction lowers core voltage by about 17\% and, because dynamic energy scales with $V^2$, cuts compute energy by roughly 31\% during the overlap.
Across a Llama~3.2 3B training step where such overlaps account for an estimated 60\% of total energy, independent V/f domains could save up to 19\% of step energy.

\section{Spatiotemporal DVFS Mechanism}
\label{sec:mechanism}

To align workload structure and the granularity of power management in a GPU, we design a \emph{spatiotemporal DVFS} mechanism that partitions the GPU's SMs into $N$ hardware V/f domains.
At runtime, the mechanism groups these $N$ hardware domains into logical domains, one per concurrent kernel class or tenant, and adjusts each domain's V/f over time, extending temporal DVFS with a spatial dimension.
We first analyze the hardware required to form $N$ V/f domains (\S\ref{sec:mech-domains}), then describe the software and firmware control loop (\S\ref{sec:mech-software}), and finally walk through a concrete execution example (\S\ref{sec:mech-example}).

\subsection{Hardware V/f Domains}
\label{sec:mech-domains}
\label{sec:cost}
\label{sec:cost-org}
\label{sec:design-hw}
\label{sec:cost-parts}
\label{sec:cost-fifo}
\begin{figure}[htbp]
  \centering
  \includegraphics[width=\columnwidth]{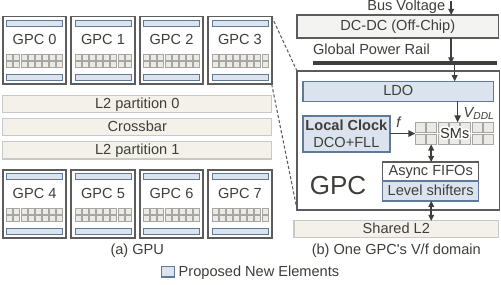}
  \caption{GPC-level V/f domain architecture: (a) a GPU partitioned into per-GPC domains around the shared L2 cache, and (b) one GPC domain, which adds an on-die digital LDO, a local DCO+FLL clock generator, and boundary level shifters while reusing existing asynchronous FIFOs.}
  \label{fig:hw}
\end{figure}

Partitioning a GPU into multiple hardware V/f domains requires three additions per domain: an on-die voltage regulator, a local clock generator, and boundary-crossing circuitry. Figure~\ref{fig:hw} illustrates these additions at GPC granularity.

\textbf{Clock Generation.} Each domain uses a digitally controlled oscillator (DCO) locked by a frequency-locked loop (FLL). These generators can switch between any two frequencies within 100~ns~\cite{mosalikanti2021fll} and avoid the bulky filter elements used in analog PLLs~\cite{fojtik2019gals,liu2020pll}.

\textbf{On-die Voltage Regulation.} Digital low-dropout (LDO) regulators offer high power density and a small footprint for per-domain integration~\cite{huang2020comparative}. Recent designs can respond to load steps within a few nanoseconds~\cite{oh2023dldo} while regulating to a digitally controlled target voltage. Efficiency, however, limits their practical tuning range. Neglecting quiescent current (typically <0.1\%), an LDO's efficiency is $\eta \approx V_{\mathrm{out}}/V_{\mathrm{in}}$. Larger input--output voltage drops reduce efficiency, making LDOs best suited to a narrow tuning range.

\textbf{Domain Boundary Crossings.} Level shifters handle crossings between different voltages, while asynchronous FIFOs handle crossings between independent clocks. Domain perimeters also require isolation rows for voltage rails, and smaller domains need more careful power delivery and decoupling to suppress switching noise. Choosing boundaries at GPC, TPC, or SM granularity therefore affects hardware overhead and is an architectural decision.

In existing GPUs, SMs within a GPC share intra-GPC logic on a common clock, while each GPC accesses L2 through an asynchronous crossing. GPC-level boundaries reuse the existing GPC-to-L2 asynchronous FIFOs and add only level shifters, incurring no additional memory latency. By contrast, TPC- or SM-level domains require new asynchronous FIFOs at every SM port, even if the intra-GPC logic retains its clock. We use GPC-level domains as our running example and evaluate GPC, TPC, and SM granularities in \S\ref{sec:cost-area}.

To run kernel classes concurrently, we group the $N$ GPC domains into logical domains, one per class, that share L2, HBM, and the board power limit. For simplicity of exposition, consider two logical domains, A and B: domain~B receives the minimum number of whole GPCs needed to fit B's kernels, and domain~A receives the rest. We allocate any unused SMs in domain~B to A's kernels, allowing A's kernels to span both domains.

Two architectural properties support this arrangement. First, a kernel's thread blocks execute independently and in any order. As blocks finish, the hardware work distributor assigns waiting blocks to available SMs~\cite{cudaguide}. Faster SMs simply complete more blocks, so domains need no cycle-level synchronization. Second, each GPC in domain~B retains a common clock and its existing L2 crossings. A's kernels can therefore use available SMs across the chip without splitting GPCs or modifying kernel code.

\subsection{Firmware and Software Control}
\label{sec:mech-software}
\label{sec:mech-step}
\begin{figure}[t]
  \centering
  \includegraphics[width=\columnwidth]{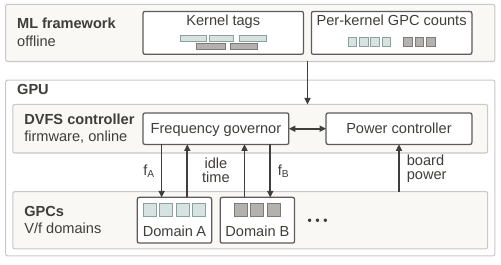}
  \caption{
    The DVFS controller of spatiotemporal DVFS.
    The frequency governor sets each domain's target clock from the domains' idle time, and the power controller holds board power at the limit.
  }
  \label{fig:control}
\end{figure}

To coordinate multiple V/f domains, the control system maps concurrent kernels to logical domains and adjusts each domain's clock $f_d$ under the power limit. VDD regulation is adjusted automatically according to the V/f lookup table.
Because individual concurrent kernels finish faster than a multi-millisecond host-driver clock change, runtime clock control must execute in GPU firmware rather than on the host.
Figure~\ref{fig:control} shows our control architecture, which decouples per-kernel domain annotation in the ML framework from runtime clock frequency and power control in GPU firmware.

During compilation or graph capture, the ML framework or compiler automatically annotates each kernel launch node in the execution graph~\cite{cudagraph,hipgraph} with two per-kernel attributes, without user intervention or kernel code changes.
A \emph{kernel tag} identifies the kernel's logical domain from its role, such as communication, decode, or tenant ID, and a \emph{GPC count} specifies the fewest whole GPCs needed to fit its thread-block grid.
Because both attributes attach to individual kernel nodes rather than to the graph as a whole, a single execution graph can capture the largest static scope of the workload, such as a full training step, while different kernels within that graph freely use different GPC partitions without splitting the capture.

At runtime, the online DVFS controller in GPU firmware coordinates a frequency governor and a power controller (Figure~\ref{fig:control}), which Algorithm~\ref{alg:control} states for any number of domains.
At microsecond-scale kernel boundaries, whenever a tagged kernel starts or finishes, the firmware applies that kernel's GPC count and switches its logical domain to the preset target clock frequency $f_d$.
At millisecond-scale iteration boundaries, such as the end of a training step or a serving iteration, the governor updates those target clock frequencies: it lowers $f_d$ for any domain with timing slack $s_d$, the time the domain can lose without delaying another domain or missing its latency target $T^{*}_{d}$, and raises $f_d$ for any domain that missed its target or delayed another by $\delta_d$.
The power controller averages board power over a sliding window, and at the limit it lowers the domain with the most slack first, so the critical domain keeps its target clock frequency.
Spatiotemporal DVFS therefore requires host involvement only to annotate kernel nodes and executes all runtime partitioning, clock frequency, and power decisions in firmware.

Algorithm~\ref{alg:governor} instantiates this online framework as a two-domain frequency governor tailored to distributed training (\S\ref{sec:res-training}), where each step alternates between non-overlapped compute in the forward pass and compute overlapped with all-reduce communication in the backward pass.
To exploit both phases, the governor sets communication domain~B to $f_B = \max F$ during all-reduces and to $f_A[\mathit{rest}]$ when no communication runs, while maintaining two target frequencies for compute domain~A: $f_A[\mathit{ov}]$ during overlap and $f_A[\mathit{rest}]$ outside overlap.
Over the initial steps, the governor records the baseline step time $T_0$ and searches across steps via binary search for the lowest $f_A[\mathit{ov}]$ that keeps domain~B's data-wait time $w_B$ within tolerance $\epsilon$, and the lowest $f_A[\mathit{rest}]$ that meets $T_0$ without triggering power-controller throttling on domain~A, denoted $\mathit{throttled}_A$, or the highest unthrottled $f_A[\mathit{rest}]$ when optimizing for speed.
Across subsequent steps, it continuously adjusts $f_A[\mathit{ov}]$ and $f_A[\mathit{rest}]$ online from measured $w_B$, step time $T$, and $\mathit{throttled}_A$, and falls back to the baseline if no frequency schedule meets $T_0$.

\begin{algorithm}[t]
  \caption{Spatiotemporal DVFS controller for $N$ domains.}
  \label{alg:control}
  \begin{algorithmic}[1]
    \Require domains $\mathcal{D}$, frequency grid $F$, power limit $P_{\max}$, latency target $T^{*}_{d}$ for each $d \in \mathcal{D}$
    \Ensure target frequency $f_d$ for each $d \in \mathcal{D}$
    \State $f_d \gets \max F$ for all $d \in \mathcal{D}$
    \Function{OnIteration}{$T_d, \delta_d, s_d$ for all $d \in \mathcal{D}$}
      \ForAll{$d \in \mathcal{D}$}
        \If{$T_d > T^{*}_{d}$ \textbf{or} $\delta_d > 0$}
          \State $f_d \gets \Call{StepUp}{F, f_d}$
        \ElsIf{$s_d > 0$}
          \State $f_d \gets \Call{StepDown}{F, f_d}$
        \EndIf
      \EndFor
      \If{$\exists d \in \mathcal{D}: T_d > T^{*}_{d}$ for $K$ consecutive iterations}
        \State $f_d \gets f^{\mathrm{base}}_{d}$ for all $d \in \mathcal{D}$
      \EndIf
    \EndFunction
    \Function{OnPowerWindow}{$\bar{P}$}
      \If{$\bar{P} > P_{\max}$}
        \State $m \gets \arg\max_{d \in \mathcal{D}} s_d$; \ $f_m \gets \Call{StepDown}{F, f_m}$
      \EndIf
    \EndFunction
  \end{algorithmic}
\end{algorithm}

\begin{algorithm}[t]
  \caption{Online two-domain governor for distributed training.}
  \label{alg:governor}
  \begin{algorithmic}[1]
    \Require tagged step graph, frequency grid $F$, baseline step time $T_0$, wait tolerance $\epsilon$
    \Ensure compute frequencies $f_A[\mathit{ov}]$ and $f_A[\mathit{rest}]$, communication frequency $f_B$
    \State $f_B \gets \max F$
    \State $f_A[\mathit{ov}] \gets \Call{BisectMin}{F,\ w_B \leq \epsilon}$
    \State $f_A[\mathit{rest}] \gets \Call{BisectMin}{F,\ T \leq T_0 \text{ and } \neg\mathit{throttled}_A}$
    \If{no $f \in F$ satisfies $T \leq T_0$}
      \State \Return baseline configuration
    \EndIf
    \For{each subsequent step with step time $T$ and B wait time $w_B$}
      \If{$w_B > \epsilon$}
        \State $f_A[\mathit{ov}] \gets \Call{StepUp}{F, f_A[\mathit{ov}]}$
      \ElsIf{$\mathit{throttled}_A$}
        \State $f_A[\mathit{rest}] \gets \Call{StepDown}{F, f_A[\mathit{rest}]}$
      \ElsIf{$T > T_0$}
        \State $f_A[\mathit{rest}] \gets \Call{StepUp}{F, f_A[\mathit{rest}]}$
      \EndIf
    \EndFor
  \end{algorithmic}
\end{algorithm}

\subsection{Spatiotemporal Execution Example}
\label{sec:mech-example}
\begin{figure}[tb]
  \centering
  \includegraphics[width=\columnwidth]{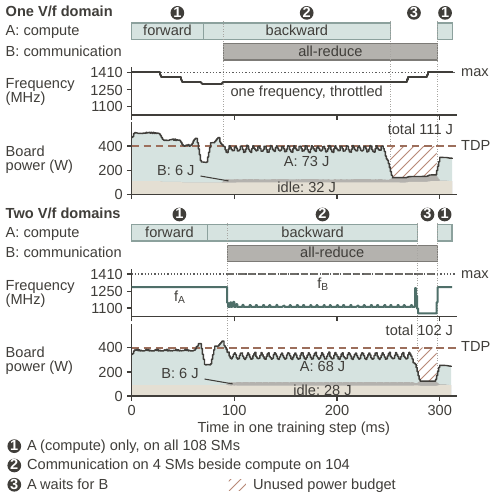}
  \caption{One training step with one and with two V/f domains, simulated to scale.
  One of four A100s in a data-parallel Llama~3.2 3B training step at 400~W, with NCCL held to four thread blocks; the power controller acts on 20~ms windows.
}
  \label{fig:step}
\end{figure}

Figure~\ref{fig:step} illustrates one distributed training step under one and two V/f domains when communication on domain~B holds the critical path alongside compute on domain~A during overlap (interval~2).
With one V/f domain (top), the forward pass in interval~1 draws more than the 400~W limit, and the power controller, which acts on 20~ms windows, lowers the chip-wide clock.
Interval~2 draws less than the limit but inherits that lower clock, which slows the critical all-reduce, while A finishes early and its SMs sit idle in interval~3.
With two V/f domains (bottom), the chip runs at $f_A$ in interval~1, and in interval~2 domain~B switches to $f_B$ while domain~A steps down to a lower $f_A$.
Running domain~A at a lower V/f stretches its backward compute across the overlap without delaying domain~B, and domain~A drops to its minimum clock while waiting in interval~3.
In interval~1, where the forward pass sustains power above the 400~W limit beyond the 20~ms window, the governor can either lower $f_A$ slightly further to trade the time saved in interval~2 for additional energy savings, as shown, or keep the power-limited clock to finish the step faster (\S\ref{sec:res-training}).
Coordinating per-domain clocks across space and time therefore spends the power budget where it shortens the critical path and lowers step energy without lengthening the step.

\section{The \sys Simulator}
\label{sec:dedale}
\label{sec:dedale-io}

\begin{figure*}[t]
  \centering
  \includegraphics[width=\textwidth]{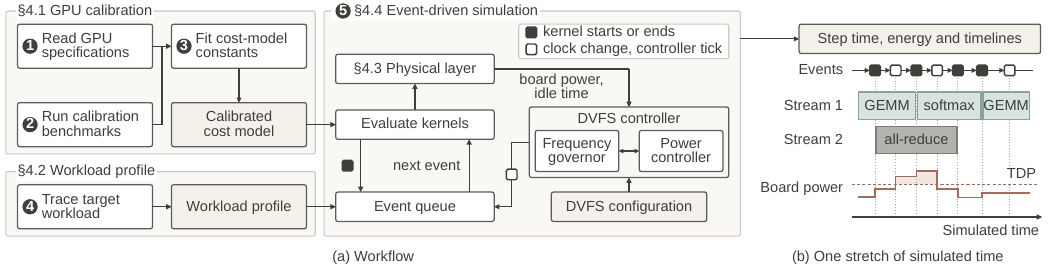}
  \caption{Overview of \sys: (a) workflow, with the event-driven engine's loop in Stage~5, and (b) one stretch of simulated time (schematic).
  Stages~1, 2, and 4 run on the real GPU, and Stages~3 and 5 run on a CPU.
}
  \label{fig:dedale}
\end{figure*}

Evaluating closed-loop power control and spatiotemporal DVFS requires modeling a timeline of kernel execution, per-domain clocks, board power, and die temperature across full workload iterations, because power throttling, thermal leakage, and cross-kernel slack evolve dynamically over time.
We build \sys, an event-driven simulator that pairs an analytical kernel-level cost model with discrete-event simulation to reconstruct full execution, power, clock, and temperature timelines in seconds (Figure~\ref{fig:dedale}).

As shown in Figure~\ref{fig:dedale}a, \sys first performs a one-time GPU calibration (\S\ref{sec:dedale-chip}) by reading device specifications (Stage~1), running microbenchmarks across frequencies (Stage~2), and fitting the kernel-level cost model (Stage~3).
For each target workload, \sys traces one iteration on the GPU to build a clock-independent workload profile (Stage~4, \S\ref{sec:dedale-profile}).
Given the kernel-level cost model, workload profile, and a DVFS configuration, the event-driven simulation loop (Stage~5, \S\ref{sec:dedale-engine}) advances simulated time across discrete events and couples with the physical layer (\S\ref{sec:dedale-phys}) to output end-to-end latency, energy, and runtime timelines (Figure~\ref{fig:dedale}b).

\subsection{Kernel-Level Cost Model}
\label{sec:dedale-chip}
\label{sec:dedale-comm}
\label{sec:dedale-calib}
The \emph{kernel-level cost model} (Stages~1--3 in Figure~\ref{fig:dedale}a) translates each kernel's hardware work into its execution time and board power at any operating clock frequency $f$.
To predict a compute kernel's duration, \sys extends the roofline model across the GPU's parallel execution resources $u$, including SM functional units, thread-block issue, L1 and L2 caches, and HBM transfers.
In isolation, resource $u$ requires time $T_u(f) = \frac{\mathrm{work}_u}{\eta_u\,\mathrm{peak}_u(f)}$ to complete its work $\mathrm{work}_u$, where $\mathrm{peak}_u(f)$ is its hardware peak throughput at clock frequency $f$ and $\eta_u \le 1$ captures instruction dependencies and access locality.
A strict roofline model takes $\max_u T_u(f)$, assuming that the slowest resource completely hides the latency of all others.
To account for imperfect overlap when multiple resources are simultaneously utilized, \sys replaces the hard maximum with an $\ell_p$ norm for $p > 1$ and adds kernel launch overhead $t_{\mathrm{launch}}(f)$:
\begin{equation}
  T(f) = t_{\mathrm{launch}}(f) + \Bigl( \sum\nolimits_{u} T_u(f)^{p} \Bigr)^{1/p}.
  \label{eq:time}
\end{equation}
Peak throughputs of SM units, L1, and L2 scale linearly with the core clock frequency $f$, whereas HBM bandwidth remains fixed at the memory clock frequency, so compute-bound kernels speed up with $f$ while HBM-bound kernels scale little.

To predict total board power $P(f,\theta)$ at clock frequency $f$ and die temperature $\theta$, \sys sums static power, excess thermal leakage, and the dynamic power of all hardware events executed over duration $T(f)$:
\begin{equation}
  P(f,\theta) = P_{\mathrm{static}}(f) + \Delta P_{\mathrm{leak}}(f,\theta) + \frac{1}{T(f)} \sum\nolimits_{j} \mathrm{count}_j\, e_j(f),
  \label{eq:power}
\end{equation}
where $P_{\mathrm{static}}(f)$ is static board power at reference temperature $\theta_{\mathrm{ref}}$ (combining idle board power and active clock-tree power), and $\Delta P_{\mathrm{leak}}(f,\theta)$ is the additional leakage as the die warms above $\theta_{\mathrm{ref}}$~\cite{energy-calculus}.
In the dynamic term, each instruction or memory-transfer event $j$ occurs $\mathrm{count}_j$ times with per-event energy $e_j(f)$.
On-chip event energy scales with core supply voltage squared as $e_j(f) = e_j^{\min}\, g(f)$, where $g(f) = (V(f)/V_{\min})^2$ above the minimum-voltage floor $V_{\min}$, whereas off-chip HBM transfers on the fixed memory rail cost a constant $e_j^{\min}$.

Unlike compute kernels, inter-GPU communication kernels use SM thread blocks to poll and copy data across GPUs.
\sys models an all-reduce of $S$ bytes on $c$ thread blocks as $T = \alpha(c,f) + S/B(c,f)$, where the message bandwidth $B(c,f)$ is a smooth minimum with exponent $q$ of the thread blocks' copy rate at SM clock frequency $f$ and a shared ceiling at L2 clock frequency $f_{\mathrm{L2}}$:
\begin{equation}
  B(c,f) = \Bigl(\bigl(c\,b(f)\bigr)^{-q} + B_{\max}(f_{\mathrm{L2}})^{-q}\Bigr)^{-1/q}.
  \label{eq:comm}
\end{equation}
The per-block copy rate $b(f)$ follows the SM clock frequency, whereas the ceiling $B_{\max}(f_{\mathrm{L2}})$ rises with the L2 datapath's clock frequency until the interconnect link saturates.
Consequently, with few thread blocks the copy loops bound the bandwidth and throughput scales with the SM clock frequency, whereas with many thread blocks the bandwidth approaches the ceiling and SM clock frequency changes have little effect.
A sweep across thread-block counts and clock frequencies calibrates $\alpha$, $b$, $B_{\max}$, and the thread blocks' power, and a polling kernel waiting for peer data draws only 10\% of that power.

Kernels running concurrently on disjoint SMs share HBM bandwidth, so when their combined demand exceeds the peak, \sys slows all their HBM transfers by a common factor and re-evaluates each kernel's time at its reduced bandwidth, while copy loops also queue behind concurrent memory requests.
A communication kernel's thread blocks also reduce the SMs available to concurrent compute kernels and add a small launch delay.

\begin{figure}[t]
  \centering
  \includegraphics[width=\columnwidth]{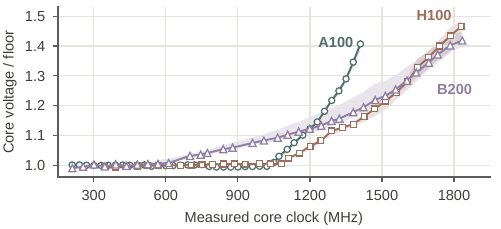}
  \caption{Core voltage inferred from board power against the measured core clock frequency.
  Bands indicate the leave-one-microbenchmark-out error range.
  }
  \label{fig:vf}
\end{figure}

To parameterize these models for a target GPU, Stages~1--3 combine device specifications with a one-time suite of synthetic microbenchmarks run across locked frequencies (Figure~\ref{fig:dedale}a).
Single-resource, pointer-chase, and empty-kernel microbenchmarks calibrate peak rates, memory latencies, and launch overheads, while operator and communication sweeps fit the efficiencies $\eta_u$ and contention parameters.
From the same locked-frequency measurements, Stage~3 infers the chip's voltage--frequency factor $g(f)$ by jointly fitting $P_{\mathrm{static}}(f)$, per-event energies, and $g(f)$ against measured board power (Figure~\ref{fig:vf}).
Above the minimum-voltage floor, core voltage rises roughly linearly with frequency across the upper frequency range of each architecture.

\subsection{Workload Profile}
\label{sec:dedale-profile}
To evaluate a target workload across arbitrary clock schedules, \sys represents one execution iteration as a clock-independent \emph{workload profile} (Stage~4 in Figure~\ref{fig:dedale}a).
Stage~4 traces a single iteration of the target workload on an unmodified GPU under its board power limit to capture the kernel launch sequence, execution streams, grid and thread-block dimensions, operator shapes, and communication message sizes.
Each traced kernel is then paired with the clock-independent hardware work required by the cost model (\S\ref{sec:dedale-chip}), collected from hardware performance counters or derived from operator dimensions.
Compute kernels record their instruction counts per SM functional unit and bytes transferred across the cache hierarchy and HBM, while communication kernels record their message sizes and assigned thread-block counts.
Stage~4 thus produces a reusable, clock-independent profile from a single traced iteration.

\subsection{Physical Layer Model}
\label{sec:dedale-phys}
\label{sec:dedale-thermal}
\label{sec:dedale-domains}
The \emph{physical layer} (Figure~\ref{fig:dedale}a) couples the kernel-level cost model to per-domain voltage regulation, multi-domain SM execution, and board-level thermal dynamics.
In a multi-domain GPU, the shared package rail supplies the highest active domain voltage, and on-die LDO regulators step that voltage down for lower-frequency domains with two power-loss terms.
First, every domain incurs a conduction drop across its LDO power switches (10~mV at maximum load).
Second, any domain regulating below the shared package rail dissipates the voltage drop as heat~\cite{hajyahya2020flexwatts} and requires a 7\% dropout margin~\cite{luria2016ldo}, so its dynamic power drawn from the rail scales linearly with domain voltage.

Across multiple V/f domains, on-chip static power and thermal leakage partition in proportion to SM count, and each domain executes its assigned thread blocks at its own voltage and frequency.
When a compute kernel expands into spare SMs inside another domain's GPCs, each thread block and its L2 accesses run at the clock of the domain hosting its SM, so the kernel's effective throughput sums across both domains.

\begin{figure}[t]
  \centering
  \includegraphics[width=\columnwidth]{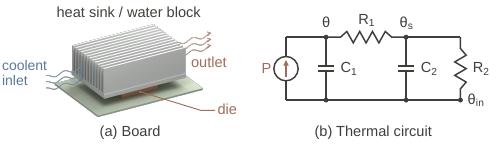}
  \caption{Two-mass thermal model of one board.
  (a) The die under a heat sink or cold plate and (b) its thermal circuit.}
  \label{fig:thermal}
\end{figure}

At the board level, die temperature $\theta$ governs excess thermal leakage $\Delta P_{\mathrm{leak}}(f,\theta)$, which grows exponentially above the reference temperature $\theta_{\mathrm{ref}}$ and scales with $g(f)$:
\begin{equation}
  \Delta P_{\mathrm{leak}}(f,\theta) = l\, g(f) \left( e^{\theta/\tau_\theta} - e^{\theta_{\mathrm{ref}}/\tau_\theta} \right),
  \label{eq:leak}
\end{equation}
where $l$ sets the leakage magnitude and $\tau_\theta$ is the characteristic temperature constant, both calibrated from runs across die temperatures.
To track $\theta$ over time, \sys uses a two-mass thermal RC model of the die (temperature $\theta$, heat capacity $C_1$) and the heat sink or cold plate (temperature $\theta_s$, heat capacity $C_2$), as shown in Figure~\ref{fig:thermal}.
Total board power $P$ heats the die, the die transfers heat to the sink across thermal resistance $R_1$, and the sink sheds heat to the coolant at inlet temperature $\theta_{\mathrm{in}}$ across $R_2$:
\begin{equation}
  C_1 \frac{\mathrm{d}\theta}{\mathrm{d}t} = P - \frac{\theta - \theta_s}{R_1}, \qquad
  C_2 \frac{\mathrm{d}\theta_s}{\mathrm{d}t} = \frac{\theta - \theta_s}{R_1} - \frac{\theta_s - \theta_{\mathrm{in}}}{R_2}.
  \label{eq:thermal}
\end{equation}
Equation~\ref{eq:thermal} models both air-cooled heat sinks and liquid-cooled cold plates through their thermal constants.
Because board power $P$ is constant between consecutive simulation events, \sys solves Equation~\ref{eq:thermal} analytically over each interval and updates leakage via Equation~\ref{eq:leak}.

\subsection{Event-Driven Loop}
\label{sec:dedale-engine}
\label{sec:design-search}
Stage~5 integrates the kernel-level cost model, workload profile, and physical layer within an \emph{event-driven loop} (Figure~\ref{fig:dedale}a).
The simulation engine advances time across four discrete event types: kernel starts, kernel completions, clock changes, and controller ticks.
Kernels on the same stream launch sequentially in traced order, kernels on separate streams execute concurrently, and a communication kernel transfers data at the pace of the slowest peer once all participating GPUs reach it.
At each event, the engine advances each active kernel's completed work and integrates board energy and temperatures across the elapsed constant-power interval (Figure~\ref{fig:dedale}b).
It then re-evaluates active kernel rates, domain idle times, and board power under the updated clocks or contention, and reschedules kernel-completion events accordingly.

To model runtime clock frequency and power control (\S\ref{sec:mech-software}), the engine schedules discrete controller-tick and clock-change events.
At periodic controller ticks, the simulated power controller updates a sliding-window average of board power, calibrated from load-burst traces, and permits brief excursions above $P_{\max}$ just as in hardware.
Whenever windowed power exceeds $P_{\max}$, a single-domain GPU steps down its shared SM clock frequency, whereas spatiotemporal DVFS throttles the domain with the most slack first.
Meanwhile, tagged kernel starts and completions schedule domain frequency transitions that take effect via clock-change events after a 50~$\mu$s transition delay, well above the 5.8~$\mu$s relocking time of our circuit design (\S\ref{sec:cost-benefit}).

This fast event-driven loop enables \sys to evaluate online DVFS controllers across consecutive iterations and to bound achievable energy and latency gains through an offline search over per-domain frequency schedules.

\section{Exploration and Evaluation}
\label{sec:results}
We first validate \sys against hardware measurements on three GPU generations, ablate its modeling terms, and introduce our evaluation methodology (\S\ref{sec:method}).
We then evaluate spatiotemporal DVFS across distributed training (\S\ref{sec:res-training}), LLM serving (\S\ref{sec:res-serving}), and multi-tenant serving (\S\ref{sec:res-tenancy}), before weighing those gains against hardware cost across domain granularities (\S\ref{sec:cost-area}).

\subsection{Simulator Validation and Experimental Setup}
\label{sec:method}
\label{sec:dedale-validation}
\label{sec:res-ablation}
We evaluate and validate \sys across three generations of datacenter GPUs: the NVIDIA A100-SXM4-40GB, H100 SXM5, and B200, with board power limits of 400~W, 700~W, and 1{,}000~W.
After a one-time calibration of a few GPU-hours per architecture, we validate \sys against held-out hardware measurements across four levels of workload complexity (Table~\ref{tab:validation}): individual compute and communication kernels, concurrent prefill and decode attention kernels on disjoint SMs, a GEMM executing beside an all-reduce on disjoint SMs, and full distributed training steps of Llama~3.2 3B, Qwen3 4B, and FSDP 8B across 256--2k tokens per GPU.
As kernel launches accumulate, \sys's prediction error shrinks from 7.6--11.1\% on single kernels to 2.7--3.0\% on full training steps on the A100 and H100.
For concurrent kernels co-running on disjoint SMs, the execution mode behind spatiotemporal DVFS, time error stays within 3.4\% across all three GPUs.
Because DVFS evaluations compare clock policies rather than absolute runtimes alone, the last row of Table~\ref{tab:validation} tests how accurately \sys predicts the change from the unmodified GPU, which we call the \emph{baseline}, to locked frequencies.
Across all three architectures, \sys predicts this policy delta within 4.8 percentage points, confirming that single-GPU calibration on the B200 accurately captures relative DVFS trends.

\begin{table}[t]
  \centering
  \caption{Mean absolute error of \sys against held-out hardware measurements (\%).}
  \label{tab:validation}
  \setlength{\tabcolsep}{3pt}
  \begin{tabular}{@{}lrrrrrr@{}}
    \toprule
     & \multicolumn{2}{c}{A100} & \multicolumn{2}{c}{H100} & \multicolumn{2}{c}{B200} \\
    \cmidrule(lr){2-3} \cmidrule(lr){4-5} \cmidrule(l){6-7}
    Test & Time & Energy & Time & Energy & Time & Energy \\
    \midrule
    Single kernels & 10.1 & 8.0 & 10.1 & 11.1 & 7.6 & 9.4 \\
    Attention, disjoint SMs & 1.6 & 4.2 & 2.5 & 6.1 & 2.8 & 12.0 \\
    GEMM beside all-reduce & 2.6 & 2.9 & 3.4 & 3.5 & 1.9$^{\dagger}$ & 3.3$^{\dagger}$ \\
    Training & 2.7 & 3.0 & 3.0 & 2.9 & 12.3$^{\ddagger}$ & 6.8$^{\ddagger}$ \\
    \midrule
    \multicolumn{7}{@{}l}{\textit{Change from the baseline to a locked frequency, points}} \\
    Training steps & 2.7 & 2.9 & 4.8 & 1.8 & 2.3$^{\ddagger}$ & 4.6$^{\ddagger}$ \\
    \bottomrule
  \end{tabular}

  \vspace{2pt}
  \raggedright\footnotesize
  $^{\dagger}$All-reduce emulated on one GPU.
  $^{\ddagger}$One GPU.
\end{table}

\begin{figure}[t]
  \centering
  \includegraphics[width=\columnwidth]{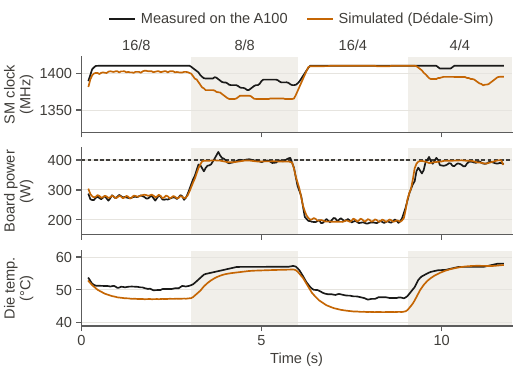}
  \caption{Simulated versus measured clock, power, and die temperature on GPU~1 of four A100s across changing training loads.
  Segment labels denote the batch size on GPU~0 and GPUs~1--3, and the dashed line marks the 400~W limit.}
  \label{fig:training-trace}
\end{figure}

To verify that \sys faithfully captures closed-loop power control and thermal dynamics over time, Figure~\ref{fig:training-trace} shows 12~s of a real run on four A100s training a 604M-parameter Transformer whose per-GPU batch size changes every 3~s.
When GPU~1 has the smaller batch, it waits inside each all-reduce and draws 200--280~W, whereas with equal batches it draws close to the 400~W limit, where the power controller lowers its clock.
Per segment, \sys tracks GPU~1's measured clock and board power within 10~MHz and 0.9\% on average, and its die temperature within 2.4~$^\circ$C on average using thermal constants calibrated on separate runs, and it tracks measured clocks within 67~MHz RMS on a held-out H100 trace.
On a single CPU core, \sys simulates one full training step in about 1.7~s, which makes exhaustive sweeps across tens of thousands of concurrent configurations practical within hours.

\begin{table}[t]
  \centering
  \caption{Mean absolute error of \sys against A100 hardware measurements when disabling one model component at a time (\%).}
  \label{tab:ablation}
  \setlength{\tabcolsep}{3.5pt}
  \begin{tabular*}{\columnwidth}{@{\extracolsep{\fill}}lrrrr@{}}
    \toprule
     & & \multicolumn{3}{c}{Model component disabled} \\
    \cmidrule(l){3-5}
    Validation metric & Full & Thermal & Power & V/f \\
     & \sys & leak. & ctrl. & scaling \\
    \midrule
    \multicolumn{5}{@{}l}{\textit{Held-out validation benchmarks (Table~\ref{tab:validation})}} \\
    \quad Single-kernel energy & 8.0 & 8.4 & -- & 34.1 \\
    \quad Training step time & 2.7 & 2.9 & 3.3 & 4.0 \\
    \quad Training step energy & 3.0 & 4.8 & 4.3 & 30.4 \\
    \quad Power-limited step energy & 2.1 & 4.5 & 12.6 & 10.4 \\
    \addlinespace[2pt]
    \multicolumn{5}{@{}l}{\textit{Dynamic-load training trace (Figure~\ref{fig:training-trace})}} \\
    \quad Segment board power & 0.9 & 2.1 & 7.6 & 3.1 \\
    \quad Segment step time & 0.6 & 2.1 & 3.6 & 9.7 \\
    \bottomrule
  \end{tabular*}

  \vspace{2pt}
  \raggedright\footnotesize
  Disabled components omit temperature-dependent leakage, closed-loop power throttling, or voltage scaling with frequency.
  The dash marks a benchmark that does not exercise the disabled component.
\end{table}

\paragraph{Ablation Study.}
To show why each physical-layer component of \sys is needed, Table~\ref{tab:ablation} disables one modeling term at a time against our A100 hardware measurements.
Each term captures a distinct physical effect.
First, the calibrated V/f curve dominates energy accuracy: holding voltage fixed as in static performance estimators drives single-kernel and full-step energy errors above 30\%, and even a naive linear $V \propto f$ assumption leaves a 14.1\% kernel energy error.
Second, the closed-loop power controller is essential under power limits: running open-loop misses hardware throttling on power-limited steps and increases step-energy and trace-power errors by 6--8$\times$.
Third, temperature-dependent leakage captures dynamic thermal drift across workloads, so omitting it more than doubles board-power error and triples step-time error across the load-varying trace (Figure~\ref{fig:training-trace}) as the die warms and cools.
Together, these three coupled models allow \sys to predict both step timing and chip-wide power within 3\% of A100 hardware.

Using \sys, the next three subsections evaluate how spatiotemporal DVFS performs across three concurrent AI workload patterns: distributed training overlapping compute and communication (\S\ref{sec:res-training}), LLM serving co-scheduling prefill and decode (\S\ref{sec:res-serving}), and multi-tenant serving sharing one GPU across models with different latency targets (\S\ref{sec:res-tenancy}).
In each workload study, we compare spatiotemporal DVFS, which sets one clock per domain, against the baseline (\S\ref{sec:bg-dvfs}) and chip-wide \emph{temporal DVFS}, which adjusts one shared clock over time.
We evaluate both controlled two-kernel sweeps, where an offline exhaustive search finds each policy's best static clocks to bound what any online governor can achieve, and end-to-end workloads running across full iterations.
All policies preserve the workload's SM partition, operate at their steady-state die temperature, and charge all on-die LDO regulator losses (\S\ref{sec:dedale-phys}).
Relative to the baseline's latency $T_0$ under the board power limit, we report the energy saved at $T_0$ and within a 0.5\% latency allowance, and the latency cut under the power limit.

\subsection{Distributed Training}
\label{sec:res-overview}
\label{sec:res-mechanism}
\label{sec:res-breakdown}
\label{sec:res-policy}
\label{sec:res-training}
\begin{table}[t]
  \centering
  \caption{Mean gains of spatiotemporal DVFS over the baseline in power-limited controlled training experiments with $r \geq 1.05$ (\%).
  Temporal DVFS's means stay at or below 0.3\% at $T_0$, 1.6\% within the allowance, and 0.2\% in latency.}
  \label{tab:scenarios}
  \setlength{\tabcolsep}{9pt}
  \begin{tabular}{@{}lrrr@{}}
    \toprule
    Gain & A100 & H100 & B200$^{\dagger}$ \\
    \midrule
    Energy saved at $T_0$ & 11.6 & 10.7 & 6.4 \\
    Energy saved, 0.5\% allowance & 12.6 & 11.1 & 6.6 \\
    Latency cut at the limit & 2.2 & 4.2 & 3.5 \\
    \bottomrule
  \end{tabular}

  \vspace{2pt}
  \raggedright\footnotesize
  $^{\dagger}$Projection: the B200's all-reduce takes its link and contention parameters from the H100's node, with link bandwidth doubled for NVLink~5.
\end{table}

We first study distributed training on one GPU of a four-GPU data-parallel node.
Controlled training experiments launch one all-reduce beside one GEMM on the remaining SMs and sweep GEMM shapes, message sizes, and communication thread-block counts.
We characterize each pair by $r$, the ratio of the all-reduce's duration to the GEMM's under the baseline, and count communication as holding the critical path when $r \geq 1.05$.
For end-to-end training, we evaluate our online training governor (Algorithm~\ref{alg:governor}, \S\ref{sec:mech-software}) against an offline look-ahead temporal search on a data-parallel Llama~3.2 3B step on A100s with NCCL held to four thread blocks at $r = 1.25$, which represents workloads that confine communication to a small share of SMs as in DeepSeek-V3~\cite{deepseekv3}.

In controlled experiments where communication holds the critical path at the power limit, a lower chip-wide clock slows the critical all-reduce alongside the GEMM, so temporal DVFS cannot turn the GEMM's slack into a lower voltage even when switching clocks at the all-reduce's edges (Table~\ref{tab:scenarios}).
At the baseline's latency $T_0$, spatiotemporal DVFS saves 11.6\% of energy on the A100 and 10.7\% on the H100, and 12.6\% and 11.1\% within the 0.5\% latency allowance, whereas temporal DVFS saves at most 0.3\% at $T_0$ and 1.6\% within the allowance.
The B200 saves 6.4\% at $T_0$ and 6.6\% within the allowance because its V/f curve is shallower over domain~A's clocks, where voltage drops to 0.88 of the baseline value compared with 0.80 on the H100.
Optimizing for speed instead, steering saved power to domain~B cuts latency by 2.2--4.2\% before domain~A becomes the critical path.

\begin{figure}[t]
  \centering
  \includegraphics[width=\columnwidth]{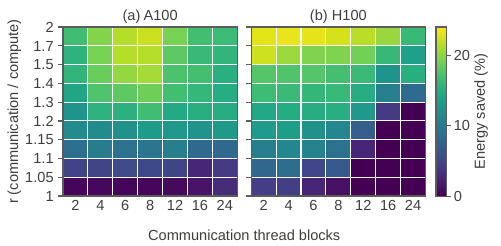}
  \caption{Median energy saved by spatiotemporal DVFS within the 0.5\% latency allowance in controlled experiments across communication thread blocks and $r$.}
  \label{fig:regime}
\end{figure}

Figure~\ref{fig:regime} shows that energy savings within the 0.5\% latency allowance grow with $r$ and depend on whether the SM clock paces communication.
With few communication thread blocks, SM copy loops pace the all-reduce, so keeping domain~B at a high clock shortens the critical path while domain~A scales down.
As additional thread blocks shift the bottleneck to the interconnect, domain~B's clock loses leverage over communication: at 16 thread blocks, savings fall to 2.5\% for $r = 1.05$--$1.1$ on the A100 and near zero up to $r = 1.2$ on the H100, and reach 16--20\% only at larger $r$ where compute has ample slack on its own.
Consequently, spatiotemporal DVFS is most effective when workloads cap communication's SM share below interconnect saturation, whereas allocating thread blocks purely for single-step speed pushes $r$ below 1.05 and leaves an average saving of only 0.7\% at $T_0$.
When the workload instead operates below the board power limit, there is no power throttling to undo and domain~B already runs at its top clock, so slowing the GEMM stretches it over more of the all-reduce and slows communication by 4--14\% through HBM contention, which requires the 0.5\% latency allowance to unlock 14.9\% energy savings on the A100 and H100 and 11.2\% on the B200.

End to end, on the A100 3B step shown in Figure~\ref{fig:step}, where overlapped all-reduces span 60.5\% of step energy at $r = 1.25$, the online governor converges within nine steps to save 8.5\% of energy per step and 8.2\% across the 60-step trace, which reaches 87\% of the offline look-ahead bound, whereas temporal DVFS finds no chip-wide clock that meets $T_0$ even with look-ahead.
Decomposing this 8.5\% step saving shows how spatial and temporal scaling combine across the chip: domain~A's GPCs save 7.9~J, domain~B's GPC spends 1.3~J of that reduction to keep the all-reduce fast, and board-wide leakage falls by a further 2.9~J because domain~A runs at a lower voltage and cools the die.
Splitting the clocks only during the overlap accounts for 4.2\% of the step energy saving, and lowering the chip-wide clock outside the overlap contributes the remaining 4.3\% because domain~B's faster all-reduce creates time slack for the non-overlapped compute kernels.
Both hardware--firmware mechanisms of \S\ref{sec:mechanism}, cross-domain SM sharing and slack-aware power throttling, are required to achieve this saving at $T_0$, and omitting cross-domain SM sharing sacrifices 4.6 percentage points in controlled runs.
Optimizing for speed instead, the same governor shortens each step by 0.8\% and still saves 6.6\% of its energy, while in energy-saving mode a sustained 8.5\% reduction across a 30-day job on 1{,}024 A100 GPUs near the 400~W limit translates to roughly 25~MWh of saved GPU energy without lengthening training time.

\subsection{LLM Serving with Chunked Prefill}
\label{sec:res-serving}
We next evaluate LLM serving with chunked prefill, where each serving iteration executes a compute-bound prefill chunk on domain~A alongside a memory-bound decode batch on domain~B.
In controlled experiments, we co-schedule one Llama~3.1 8B layer's prefill on domain~A with a concurrent decode batch on 16 or 32 SMs in domain~B, and sweep the prefill chunk length, decode batch size, and context length.
Analogous to training, we define $r$ as the ratio of decode duration to prefill duration under the baseline, so decode holds the critical path when $r \geq 1.05$.

At the A100's power limit, spatiotemporal DVFS saves 9.8\% of iteration energy on average in controlled runs by slowing prefill when decode holds the critical path, and 3.3\% by slowing decode when decode finishes early, whereas temporal DVFS saves under 0.1\% in both regimes.
With a 0.5\% latency allowance, decode-critical savings at the A100's power limit rise to 14.1\%, where an online governor that updates clocks once per iteration reaches 13.4\%.
Optimizing for speed instead, spatiotemporal DVFS cuts the latency of these power-limited, decode-critical iterations by 1.1\%, whereas temporal DVFS achieves no reduction.
Below the power limit, slowing prefill within the 0.5\% latency allowance saves 19.4\% of decode-critical iteration energy on the A100, 9.6\% on the H100, and 8.5\% on the B200.

In end-to-end serving of Llama~3.1 8B with 8k/1k input/output tokens, where vLLM schedules each iteration under a 2{,}048-token budget and a per-iteration search selects the clocks, energy savings track how often mixed prefill--decode iterations occur and how many decode requests the KV cache admits.
On an 80~GB A100, where large KV-cache capacity sustains large decode batches across mixed iterations, spatiotemporal DVFS saves 2.4\% of total run energy at $T_0$ with a fixed GPC partition and 4.6\% when dynamically repartitioning GPCs each iteration, whereas temporal DVFS saves under 0.1\%.
On the H100, the same per-iteration search saves 1.3\% of energy across power-limited mixed iterations or, optimizing for speed instead, shortens the end-to-end run by 0.8\%.
Across both controlled and end-to-end serving, independent V/f domains turn prefill's compute slack during memory-bound decode into up to 19.4\% iteration energy savings and 4.6\% total serving energy savings that chip-wide temporal DVFS cannot access.

\subsection{Multi-Tenant Serving}
\label{sec:res-tenancy}
\begin{figure}[t]
  \centering
  \includegraphics[width=\columnwidth]{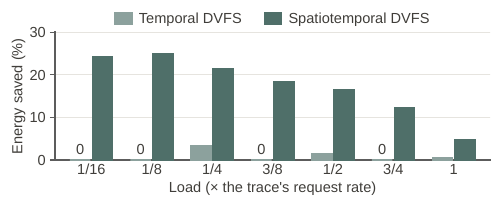}
  \caption{Energy saved in simulated three-tenant serving on an A100 across loads, with the latency-critical tenant held to its baseline latency.
  Bars show the mean of two request draws.}
  \label{fig:tenants}
\end{figure}

In our third workload study, we evaluate multi-tenant serving, where multiple models with distinct latency targets share a single GPU across three V/f domains.
One latency-critical Llama~3.2 3B tenant and two relaxed-SLO Llama~3.1 8B tenants share an A100 across 2, 2, and 3 GPCs, with one logical domain per tenant, and serve requests from the Azure conversation trace~\cite{splitwise}.
Each domain switches its clock whenever its tenant's batch starts or completes, and we measure the energy saved while keeping the latency-critical tenant's median and 99th-percentile time to first token (TTFT) and time per output token (TPOT) no worse than the baseline and holding the two 8B tenants within their 2~s TTFT and 100~ms TPOT SLOs.

Across seven request loads, per-tenant V/f domains save 17.6\% of energy on average and up to 25.0\% at individual loads (Figure~\ref{fig:tenants}).
Spatiotemporal DVFS achieves this by holding the latency-critical tenant's GPCs at the maximum clock while scaling the two relaxed-SLO tenants down to 1{,}005~MHz, or to at most 1{,}215~MHz at the highest loads where their TPOT target binds, which saves energy on five of the seven GPCs without delaying critical requests.
In contrast, a single chip-wide domain cannot slow the other tenants whenever the latency-critical tenant is active: temporal DVFS saves nothing at four of the seven loads and averages at most 3.4\% energy savings, or at most 6.9\% in any single trace draw.
Even when the latency-critical tenant is governed by an explicit SLO rather than baseline latency, per-tenant V/f domains still save up to 7 percentage points more energy than temporal DVFS and show that spatial V/f isolation is essential whenever tenants with heterogeneous SLOs share a GPU.

\subsection{Hardware Cost and Domain Granularity}
\label{sec:cost-benefit}
\label{sec:cost-method}
\label{sec:cost-area}
\label{sec:disc-vf}
Finally, we evaluate the hardware area, power, and timing overheads of partitioning a GPU into per-GPC, per-TPC, or per-SM V/f domains (Table~\ref{tab:cost-area}).
To bound these costs, we design and lay out the digital LDOs, clock generators, level shifters, and asynchronous FIFOs in the predictive 7~nm ASAP7 process~\cite{clark2016asap7} at the A100's N7 node~\cite{a100wp} with OpenROAD~\cite{ajayi2019openroad}, ngspice, and gLayout~\cite{hammoud2024glayout}, and report ranges across conservative supply-voltage and port-width bounds.
At GPC granularity, independent V/f domains incur minimal overhead: seven per-GPC domains add only 0.09--0.65\% die area on the A100, or under 0.02\% when reusing existing per-GPC power gates, and eight domains add 0.15--1.15\% on the H100 and 0.10--0.78\% on the B200.
Because LDO power switches scale with total chip current rather than domain count, they account for over 90\% of this area and 2.7--4.9~W of conduction loss on the A100 across all three granularities, whereas control, clock, and level-shifter circuits draw at most 0.2--0.3~W.
On the timing side, reusing existing GPC-to-L2 asynchronous crossings adds zero memory latency, each clock generator relocks within 5.8~$\mu$s, and each LDO responds within about 1~ns so a whole GPC's intrinsic capacitance absorbs load steps without extra decoupling capacitors.

\begin{table}[t]
  \centering
  \caption{Hardware overhead and energy saved by V/f domain granularity.}
  \label{tab:cost-area}
  \label{tab:gran-gain}
  \setlength{\tabcolsep}{2.6pt}
  \begin{tabular*}{\columnwidth}{@{\extracolsep{\fill}}lrrr@{}}
    \toprule
    Domains & Per GPC & Per TPC & Per SM \\
    \midrule
    \multicolumn{4}{@{}l}{\textit{Die area overhead (\%)}} \\
    \quad A100 & 0.09--0.65 & 0.10--0.88 & 0.11--0.90 \\
    \quad H100 & 0.15--1.15 & 0.17--1.43 & 0.18--1.45 \\
    \quad B200 & 0.10--0.78 & 0.11--0.93 & 0.12--0.95 \\
    \multicolumn{4}{@{}l}{\textit{Added power on the A100 (W)}} \\
    \quad Digital LDOs$^{\dagger}$ & 2.7--4.9 & 2.7--4.9 & 2.7--4.9 \\
    \quad FIFOs on the L2 clock$^{\dagger}$ & 0 & 0.7--1.2 & 0.7--1.2 \\
    \quad FIFOs on their own clock$^{\dagger}$ & 0 & 17.0--30.6 & 17.0--30.6 \\
    \quad Control, clocks, level shifters & 0.2 & 0.2 & 0.3 \\
    \multicolumn{4}{@{}l}{\textit{Energy saved (\%)}$^{\ddagger}$} \\
    \quad A100 & 11.6 & 12.0 & 12.0 \\
    \quad H100 & 10.7 & 10.5 & 10.5 \\
    \quad B200 & 6.4 & 6.9 & 6.9 \\
    \bottomrule
  \end{tabular*}

  \vspace{2pt}
  \raggedright\footnotesize
  $^{\dagger}$Included in the simulated energy model (\S\ref{sec:dedale-phys}).
  $^{\ddagger}$Mean energy saved at $T_0$ across the power-limited controlled training experiments of Table~\ref{tab:scenarios}, with FIFOs on the L2 clock.
\end{table}

Subdividing GPCs into per-TPC or per-SM domains provides negligible additional energy savings while introducing clock-crossing and capacitance penalties (Table~\ref{tab:gran-gain}).
Across the $T_0$ energy search of \S\ref{sec:res-training}, per-TPC and per-SM domains perform identically because the all-reduce occupies whole TPCs, and both change average energy savings by at most 0.5 percentage points when the GPC's shared logic runs on the L2 clock: per-GPC domains already execute domain~A's thread blocks on the spare SMs inside domain~B's GPC, so finer domains only lower the clock of those few spare SMs.
Moreover, splitting a GPC requires new per-SM asynchronous FIFOs in front of its shared logic: if that logic runs on its own clock, those FIFOs draw 17.0--30.6~W on the A100 and add a 10-cycle crossing penalty per memory access, which turns the A100's net energy saving negative and cuts the H100 and B200 savings to 3.5--5.8\% and 0.9--3.0\%.
Finally, isolated TPC and SM domains lack a full GPC's intrinsic capacitance and require explicit MOS decoupling capacitors that would consume up to 5.3\% and 17\% of the die, which makes the GPC the natural architectural granularity for spatiotemporal DVFS on GPUs.

\section{Related Work}
\label{sec:related}

\paragraph{Concurrent Execution}
To hide communication and memory latency, modern ML systems increasingly overlap kernels with distinct resource bottlenecks on disjoint SMs of one GPU.
Training frameworks and compilers partition SMs, decompose or slice tensors, pipeline nanobatches, or fuse communication into computation kernels to overlap inter-GPU communication with computation~\cite{pytorchddp,seqparallel,mcoretpoverlap,pytorchfsdp,coconet,overlapdecomp,t3,centauri,lancet,megascale,domino,deepseekv3,flux,tilelink,tritondist,concerto,syncopate,inflight}.
LLM serving systems likewise co-schedule prefill chunks, decode batches, and cross-GPU communication within a GPU~\cite{sarathiserve,podattention,nanoflow,tokenweave,vllmdbo}.

\paragraph{GPU Simulators}
Cycle-level and tile-level GPU simulators and their power models~\cite{accelsim,gpuwattch,accelwattch,flashgpusim,gputilesim} track fine-grained pipeline activity across SMs and memory partitions, which makes simulating full LLM training steps and multi-step serving runs prohibitively slow.
Analytical and learning-based kernel predictors~\cite{pipeweave,perfir} as well as system-level LLM simulators~\cite{llmcompass,vtrain,vidur} run orders of magnitude faster, but they assume fixed operating clocks and model neither voltage--frequency scaling nor runtime power control.
In contrast, \sys models DVFS transitions over both time and space across concurrent kernels in an event-driven loop, and pairs analytical kernel-level predictions with a realistic hardware physical layer.

\paragraph{Hardware DVFS Mechanisms}
Prior GPU power management schemes primarily operate on a single V/f domain across all SMs or across server nodes.
This has led to runtime controllers that adjust a GPU's clock or power limit across serving phases or load levels~\cite{azure-llm-power} or co-located tenants~\cite{lithos}.  %
Inside the hardware, integrated voltage regulators enable per-core V/f domains in commercial CPUs~\cite{burton2014fivr,toprak2014power8} and in CPU and GPU core studies~\cite{kim2008percore,kim2016ivr}, and architecture studies explore spatial V/f domains for NPUs~\cite{enpu} and GPUs~\cite{gpuwattch,pcstall,powerweave}.
In particular, prior work predicts wavefront stalls to scale compute-unit clocks in single GPGPU applications~\cite{pcstall}.
PowerWeave~\cite{powerweave} assigns separate clocks to co-located workloads at the operating-system level, but coarsely emulates each domain on a separate GPU.
Unlike these prior studies, our work coordinates per-GPC V/f domains in firmware at kernel boundaries for concurrent AI workloads and models domains that share one chip's L2, HBM, supply rail, and power controller.

\paragraph{Energy Optimization for ML Workloads}
Energy optimizers tune batch sizes and/or power limits across training jobs and inference deployments, slow off-critical pipeline stages, or co-optimize kernel overlap and SM allocation, all with one shared SM frequency~\cite{zeus,perseus,kareus,throttllem,dynamollm}.
These optimizers remain at the software level and do not explore new hardware mechanisms for concurrent kernel energy optimization.

\section{Conclusion}
\label{sec:conclusion}

The evolution of AI systems has led to heterogeneous kernels executing concurrently on a single GPU, where co-running kernels have distinct resource bottlenecks or latency targets and not all kernels lie on the critical path.
Aligned with such workloads, we design a spatiotemporal DVFS mechanism for GPUs that assigns independent V/f domains to disjoint SM groups and uses software-level metadata to guide firmware-driven V/f transitions over time and space.
To examine the performance and energy gains of this mechanism, we build \sys, an event-driven GPU simulator that models concurrent kernel execution and physical hardware layer effects at high fidelity.
\sys, calibrated across three generations of NVIDIA GPU microarchitectures, demonstrates that GPC-level V/f domains are the hardware sweet spot and offer substantial potential for reducing both execution time and energy consumption.
We hope that \sys will serve as a useful tool for future research in chip-level power management and lead to richer hardware--software co-design for rapidly evolving AI workloads.

\begin{acks}
The authors thank Google Cloud for providing compute resources and Google Research for supporting this work.
This work was also supported in part by the Office of Naval Research (ONR) under Award N000142512316, NSF grant CCF-2450085, and DARPA ML2P Award HR0011-26-9-E190.
Jae-Won Chung is additionally supported by the Kwanjeong Educational Foundation and the Rackham Predoctoral Fellowship.
\end{acks}

\bibliographystyle{ACM-Reference-Format}
\bibliography{refs}

\end{document}